\documentclass[aps,prl,reprint,amsmath,amssymb,superscriptaddress]{revtex4-2}

\usepackage{graphicx}
\usepackage{bm}
\usepackage{dsfont}           %
\usepackage{xcolor}
\usepackage{hyperref}
\hypersetup{colorlinks, linkcolor={red!50!black}, citecolor={blue!50!black}, urlcolor={blue!80!black}}

\newcommand{\dd}{\mathrm{d}}                    %
\newcommand{\E}{\mathbb{E}}                     %
\newcommand{\Tr}{\operatorname{Tr}}             %
\newcommand{\one}{\mathds{1}}                   %
\newcommand{\Hil}{\mathcal{H}}                  %
\newcommand{\Lgen}{\mathcal{L}}                 %
\newcommand{\rhoss}{\rho_{\mathrm{ss}}}         %
\newcommand{\rbar}[1]{\bar{\rho}_{#1}}          %
\newcommand{\mean}[1]{\langle #1 \rangle}       %
\newcommand{\tauav}{\mean{\tau}}                %
\newcommand{\Nav}{\mean{N}}                     %
\newcommand{\muF}{\mu_F}                        %
\newcommand{\Conc}{\mathcal{C}}                 %
\newcommand{\FQ}{F_Q}                           %
\newcommand{\ket}[1]{|#1\rangle}
\newcommand{\bra}[1]{\langle #1|}

\newtheorem{proposition}{Proposition}
\newtheorem{theorem}{Theorem}

\begin{document}

\title{Quantum Steady States under Resetting: Sharp Restart Is Optimal}

\author{Daniel Freedman}
\email{dfreedman@tauex.tau.ac.il}
\affiliation{School of Mathematical Sciences, Tel Aviv University, Tel Aviv 6997801, Israel}

\date{\today}

\begin{abstract}
Resetting a quantum system at random times drives it into a steady state that can carry entanglement absent from the reset state. We show that for unconditional renewal resetting every steady state is a size-biased mixture of the time averages generated by periodic (sharp) restart. Sharp restart therefore maximizes every convex figure of merit, including concurrence, negativity and quantum Fisher information; under a cap on the reset rate, the optimum alternates between at most two periods. In models studied recently, a fixed period beats all protocols proposed so far.
\end{abstract}

\maketitle

Resetting a stochastic process to its initial condition at random times is one of the simplest ways to drive it out of equilibrium~\cite{Evans2011Diffusion,Evans2020Review}. Classically, resetting creates nonequilibrium steady states~\cite{Evans2011Diffusion,Eule2016NESS,Pal2016TimeDependent} and can speed up search. A central result is that, among all restart strategies, restart at fixed intervals---sharp restart---minimizes the mean completion time of any first-passage process~\cite{Pal2017First,Chechkin2018Random}. This optimality can fail when the completion time is averaged over a broad distribution of targets~\cite{Evans2025Prevails}. Resetting has since been brought to quantum systems~\cite{Mukherjee2018Quantum,Rose2018Spectral,Perfetto2021Designing,Magoni2022Emergent,Turkeshi2022Entanglement,Sevilla2023Dynamics,Kulkarni2023Generating,Wald2025Discrete}, where repeated reinitialization, by measurement and re-preparation or by swapping in a fresh ancilla~\cite{Puente2024Ancilla}, turns reversible dynamics into a mixed steady state. Such steady states can carry quantum correlations~\cite{Magoni2022Emergent,Kulkarni2023Generating,Ghosh2026Pairwise,Gotta2026Scars}, and they have been measured on superconducting qubits~\cite{Murauer2026Entanglement}. Restart also speeds up quantum first detection~\cite{Yin2023Restart,Yin2024Instability,Yin2025Uncertainty}.

This raises a design question: which statistics of the reset times produce the best steady state for a given purpose, such as maximal entanglement between two qubits or maximal sensitivity of a sensor? Most studies fix a constant reset rate and optimize it~\cite{Kulkarni2023Generating,Wald2025Discrete,Murauer2026Entanglement}. Carollo and Wald recently showed that an age-dependent reset probability can beat every constant one~\cite{Carollo2026NonMarkov}. The space of protocols is infinite dimensional, however, and it has not been known what the optimum is.

Here we answer this question for unconditional renewal resetting. Every steady state is a mixture of the time averages produced by sharp restart, weighted by the size-biased law of the waiting time. As a consequence, sharp restart is optimal for every convex figure of merit, a class that contains the standard entanglement and coherence measures and the quantum Fisher information (QFI). With a cap on the reset rate, the optimum is a random choice between at most two periods. On a solvable two-qubit example and on the models of two recent studies~\cite{Carollo2026NonMarkov,Murauer2026Entanglement}, a fixed period outperforms every protocol considered there, typically by a wide margin. The theorem does not extend to non-convex figures of merit, and we give an example in which sharp restart loses.

\textit{Setup.}---Consider a quantum system with finite-dimensional Hilbert space $\Hil$. Between resets it evolves under a generator $\Lgen$, either unitary, $\Lgen\rho = -i[H,\rho]$, or of Lindblad form. Starting from the reset state $\rho_0$, its state at a time $a$ after the last reset---the \emph{age}---is $\rho(a) = e^{a\Lgen}\rho_0$. A reset replaces the state by $\rho_0$ instantaneously and regardless of the state (unconditional resetting). The waiting times between resets are independent with law $F$, survival function $S(a) = \Pr(\tau > a)$ and finite mean $\tauav = \int_0^\infty S(a)\,\dd a$. Equivalently, one may specify the reset rate $\gamma(a)$ at age $a$, with $S(a) = \exp[-\int_0^a \gamma(s)\,\dd s]$. Poisson resetting has $S(a) = e^{-ra}$; sharp restart with period $T$ has $S(a) = \one[a<T]$.

The long-time average of the state along a single run is
\begin{equation}
\rhoss = \lim_{t\to\infty}\frac{1}{t}\int_0^t \rho\big(a(s)\big)\,\dd s = \frac{1}{\tauav}\int_0^\infty S(a)\,\rho(a)\,\dd a
\label{eq:rhoss}
\end{equation}
with probability one. This follows from the renewal--reward theorem~\cite{Ross1996Stochastic} and mirrors classical results~\cite{Eule2016NESS,Pal2016TimeDependent} (see also Refs.~\cite{Perfetto2021Designing,Sevilla2023Dynamics} and the End Matter). The stationary age density $w(a) = S(a)/\tauav$ is nonincreasing: a cycle that reaches age $a'$ passes through every younger age, so younger ages are occupied at least as often as older ones. For Poisson resetting, $w(a) = re^{-ra}$ and Eq.~\eqref{eq:rhoss} is the steady state of the Lindblad equation $\dot\rho = \Lgen\rho + r(\rho_0\Tr\rho - \rho)$~\cite{Rose2018Spectral,Perfetto2021Designing}.

Why define the steady state through a long-time average along one run, rather than through the ensemble-averaged state, which may seem more natural? Because the ensemble-averaged state need not settle down. Under sharp restart with period $T$, runs started from a reset at $t=0$ all reset at the same instants, so the ensemble-averaged state at time $t$ is $\rho(t\bmod T)$: it oscillates forever and has no limit. The same can happen for any lattice $F$, whose waiting times are multiples of a common step. The time average~\eqref{eq:rhoss}, by contrast, exists for every $F$, and it has the properties expected of a steady state. For every $F$, $\rhoss$ is stationary in the ensemble sense: if the initial age is drawn from $w$, the ensemble-averaged state equals $\rhoss$ at all times (End Matter). For nonlattice $F$ the ensemble-averaged state also converges to $\rhoss$ from a fixed initial age~\cite{Feller1971Introduction}. Under sharp restart, $\rhoss$ is the average of the periodic ensemble state over one period, and aperiodic protocols arbitrarily close to sharp restart do converge, as we check below.

The state $\rhoss$ describes the system at a time that is independent of the reset clock, which is the natural situation in three settings. First, a resource is used at times chosen by its user, uncorrelated with the resets: an entangled pair refreshed in the background and drawn on demand, or a sensor that an external party reads out at times of its own choosing. A single request at a uniformly random time in a long run receives $\rhoss$, and so, on average, do requests that arrive as a Poisson process, since Poisson arrivals see time averages~\cite{Wolff1982PASTA}. Second, the environment may reset the system autonomously, for instance through a dissipative channel, such as a strongly damped ancilla, that returns it to $\rho_0$ without any measurement. Such a reset leaves no classical record of when it happened, so no observer can condition on the reset times. Third, measurements that are not time-stamped relative to the resets accumulate the statistics of $\rhoss$. If the reset times are recorded, one can instead condition on the age~\cite{Murauer2026Entanglement}. The best one can then do is to use the system only at the best age, a point on the reset-free trajectory; the question becomes when to use the system rather than how to reset it, and we do not consider that problem here.

\textit{Sharp restarts as building blocks.}---Let
\begin{equation}
\rbar{T} = \frac{1}{T}\int_0^T \rho(a)\,\dd a
\label{eq:box}
\end{equation}
denote the box average, the steady state~\eqref{eq:rhoss} of sharp restart with period $T$. Every renewal protocol produces a mixture of these states.

\begin{proposition}\label{prop:mixture}
For any waiting-time law $F$ with $\tauav<\infty$,
\begin{equation}
\rhoss = \int_{(0,\infty)} \muF(\dd T)\,\rbar{T},
\qquad
\muF(\dd T) = \frac{T\,F(\dd T)}{\tauav}.
\label{eq:mixture}
\end{equation}
\end{proposition}

\textit{Proof.} Insert the definitions~\eqref{eq:box} and~\eqref{eq:mixture}. The factor $T$ of the size-biased law cancels the factor $1/T$ of the box average, and writing the upper limit of the age integral as an indicator gives
\begin{equation*}
\int\muF(\dd T)\,\rbar{T} = \frac{1}{\tauav}\int F(\dd T)\int_0^\infty\one[a<T]\,\rho(a)\,\dd a .
\end{equation*}
The integrand has trace norm at most $\one[a<T]$, and $\int F(\dd T)\,T = \tauav<\infty$, so by Fubini's theorem the two integrals can be exchanged. The integral over $T$ is then $\int F(\dd T)\,\one[a<T] = \Pr(\tau>a) = S(a)$, and what remains is the right-hand side of Eq.~\eqref{eq:rhoss}. $\square$

\begin{figure}[t]
\includegraphics[width=\columnwidth]{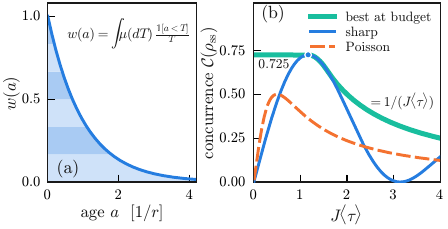}
\caption{(a)~A nonincreasing age density is a mixture of uniform densities: each horizontal slice (shading) is the age density of sharp restart with some period $T$, weighted by the size-biased law $\mu(\dd T)$. Shown is Poisson resetting, $w(a) = re^{-ra}$. (b)~Two-qubit example: stationary concurrence vs mean reset interval for Poisson resetting at rate $1/\tauav$, sharp restart with period $T=\tauav$, and the best renewal protocol with mean waiting time at least $\tauav$ (thick line). All three are compared at the same mean reset interval; the sharp-restart curve is not optimized over $T$, and its maximum (dot) is the unconstrained optimum. The thick line equals the bound $1/(J\tauav)$ for $J\tauav\ge\pi/2$, sharp restart with $T=\tauav$ for $JT^*\le J\tauav\le\pi/2$, and the unconstrained optimum $0.725$ for $J\tauav\le JT^*\approx1.17$. Plotted with code written with the assistance of Claude (Anthropic).}
\label{fig:toy}
\end{figure}

The proof has a probabilistic reading, which also explains why the mixing measure is the size-biased law $\muF$ and not $F$ itself. Look at the system at a random time, and ask two questions. First, how long is the cycle that contains this time? In a long run of duration $t$ there are about $t\,F(\dd T)/\tauav$ cycles of length in $\dd T$, each lasting $T$, so together they cover a fraction $T\,F(\dd T)/\tauav = \muF(\dd T)$ of the time. Long cycles cover more of the time axis and are therefore overrepresented: the cycle containing a random time has mean length $\E[\tau^2]/\tauav\ge\tauav$, which is $2\tauav$ for Poisson resetting. This is the inspection paradox~\cite{Pal2022Inspection,Feller1971Introduction}. Second, where within that cycle does the random time fall? Uniformly, so the age is uniform on $[0,T)$, and averaging the state over it gives $\rbar{T}$. Averaging the second answer over the first gives Eq.~\eqref{eq:mixture}. The same statement for the age density alone reads $w(a) = \int\muF(\dd T)\,\one[a<T]/T$: a nonincreasing density is a mixture of uniform densities, which is Khintchine's representation of monotone densities~\cite{Feller1971Introduction}. Fig.~\ref{fig:toy}(a) shows it: each horizontal slice of the area under $w$ is a uniform density on some interval $[0,T)$. For Poisson resetting, $\muF(\dd T) = r^2 T e^{-rT}\dd T$ is a Gamma law, the law of the sum of the age and the remaining time, two independent exponential variables.

The converse also holds. Every probability measure $\mu$ on $(0,\infty)$ with $h = \int\mu(\dd T)/T < \infty$ is the size-biased law of exactly one waiting-time law, $F(\dd T) = \mu(\dd T)/(hT)$: this $F$ is normalized, its mean is $\tauav = \int T\,F(\dd T) = 1/h$, and $T\,F(\dd T)/\tauav = \mu(\dd T)$. The condition $h<\infty$ excludes only measures with so much weight at short periods that the reset rate $1/\tauav = h$ would be infinite. Choosing a protocol is therefore the same as choosing a probability measure $\mu$ over periods, and the steady states reachable by renewal resetting are exactly the mixtures $\int\mu(\dd T)\,\rbar{T}$. They form the convex hull of the curve $\{\rbar{T}: T>0\}$, up to closure; the closure adds limits such as $\rho_0$ itself, reached only by resetting infinitely often.

\textit{Sharp restart is optimal.}---Let $\Phi$ be a continuous figure of merit to be maximized.  Using the standard definition, $\Phi$ is convex if $\Phi(\lambda\rho+(1-\lambda)\sigma)\le\lambda\Phi(\rho)+(1-\lambda)\Phi(\sigma)$. Then we have the following result:

\begin{theorem}\label{thm:main}
If $\Phi$ is convex, every renewal protocol obeys
\begin{equation}
\Phi(\rhoss) \le \int\muF(\dd T)\,\Phi(\rbar{T}) \le \sup_{T>0}\Phi(\rbar{T}).
\label{eq:main}
\end{equation}
\end{theorem}

\textit{Proof.} By Proposition~\ref{prop:mixture}, $\rhoss$ is the mean of the states $\rbar{T}$ under the probability measure $\muF$.  The first inequality follows from Jensen's inequality.  Specifically, for a finite mixture the first inequality is the definition of convexity, extended to many terms by induction. For a general $\muF$ it is Jensen's inequality, which follows from the finite case by approximating $\muF$ with finitely supported measures, using the continuity of $\Phi$ and of $T\mapsto\rbar{T}$. The second inequality bounds an average by a supremum. $\square$

The supremum is attained by sharp restart at an optimal period $T^*$, or approached as $T\to0$ or $T\to\infty$. As $T\to0$ it equals $\Phi(\rho_0)$ and resetting does not help; as $T\to\infty$ it equals $\Phi$ of the long-time average of $\rho(a)$, so sampling the reset-free evolution at a random time is optimal. Convex figures of merit include most quantities used to quantify quantum resources: the purity $\Tr\rho^2$, the negativity~\cite{Vidal2002Computable}, the concurrence~\cite{Hill1997Entanglement,Wootters1998Entanglement}, the entanglement of formation and the relative entropy of entanglement~\cite{Plenio2007Introduction}, the $\ell_1$ and relative-entropy measures of coherence~\cite{Baumgratz2014Quantifying}, and the QFI $\FQ(\rho,G)$ for a generator $G$~\cite{Braunstein1994Statistical,Toth2014Metrology}. The logarithmic negativity is not convex but is an increasing function of the negativity, so it has the same maximizer. A linear functional $\Tr(O\rho)$ is both convex and concave, so sharp restart gives both its maximum and its minimum; for a concave function such as the von Neumann entropy it gives the minimum. The middle term in Eq.~\eqref{eq:main} is a quantitative bound in its own right: no protocol does better than the size-biased average of its sharp-restart values.

Equation~\eqref{eq:mixture} also gives a no-go result. The separable states form a convex set, so $\rhoss$ is separable whenever $\rho(a)$ is separable for all $a$. Unconditional renewal resetting therefore cannot create entanglement that the reset-free dynamics does not, for instance between noninteracting subsystems reset to a product state.

Theorem~\ref{thm:main} is the steady-state counterpart of the optimality of sharp restart for first passage~\cite{Pal2017First,Chechkin2018Random}. There the objective, the mean completion time, is a ratio of two expectations over the restart law; here the steady state itself is linear in $\muF$, so the argument extends to any convex function of the state.

\textit{Reset budget.}---Resets cost time and fidelity, so it is natural to cap their rate, $\tauav\ge\tau_{\min}$. By the converse above, $1/\tauav = \int\mu(\dd T)/T$, so the cap is a single linear constraint on $\mu$.

\begin{proposition}\label{prop:budget}
For convex $\Phi$, the maximum of $\Phi(\rhoss)$ over renewal protocols with $\tauav\ge\tau_{\min}$ is attained, or approached, by a protocol whose waiting time takes at most two values.
\end{proposition}

The objective $\mu\mapsto\Phi\big(\int\mu(\dd T)\,\rbar{T}\big)$ is convex, so its maximum over the constraint set is attained at an extreme point of that set, and the extreme points of a set of probability measures cut out by one linear constraint have at most two atoms~\cite{Winkler1988Extreme,Pinelis2012Extreme} (End Matter). In words: if the support of $\mu$ contained three or more periods, weight could be shifted among them in two opposite directions while keeping both the normalization and the budget fixed, so $\mu$ would be the midpoint of two admissible measures and, by convexity, not better than one of them. Because $F$ and $\muF$ have the same support, the optimal protocol waits either $T_1$ or $T_2$, chosen at random. A mixture can beat every single admissible period because the budget constrains only an average over the periods used: a short period that is good but too frequent on its own can be paid for by a long one.

\textit{Example.}---Two qubits with $H = J\sigma^x\otimes\sigma^x$, reset to $\ket{00}$, evolve as $\ket{\psi(a)} = \cos(Ja)\ket{00} - i\sin(Ja)\ket{11}$, which is maximally entangled at $Ja=\pi/4$. For any age density the steady state lies in the span of $\ket{00}$ and $\ket{11}$ with coherence $\bra{00}\rhoss\ket{11} = \tfrac{i}{2}\mean{\sin 2Ja}_w$, so its concurrence is $\Conc = |\mean{\sin 2Ja}_w|$~\cite{Hill1997Entanglement,Wootters1998Entanglement}. Sharp restart gives $\Conc(T) = g(2JT)$ with $g(x) = (1-\cos x)/x$, maximal at $\tan(x/2)=x$: $JT^*\approx1.166$ and $\Conc^*\approx0.7246$. Poisson resetting gives $\Conc = 2Jr/(r^2+4J^2)$, at most $1/2$. By Theorem~\ref{thm:main} no renewal protocol exceeds $0.7246$, although the trajectory reaches $\Conc=1$: because $w$ is nonincreasing, the steady state always carries the weight of young ages, at which the state is still weakly entangled.

With a reset budget, $g(x)\le 2/x$ together with $\int\mu(\dd T)/T = 1/\tauav$ gives $\Conc\le 1/(J\tauav)$ for every protocol (End Matter), with equality when $\mu$ is supported on periods with $2JT$ an odd multiple of $\pi$. At $J\tauav=\pi$, for instance, Poisson resetting gives $\Conc\approx0.155$ and the best single period $0.215$, while waiting $\pi/(2J)$ or $3\pi/(2J)$ with equal probability reaches the bound $1/\pi\approx0.318$ [Fig.~\ref{fig:toy}(b)].

\begin{figure*}[t]
\includegraphics[width=\textwidth]{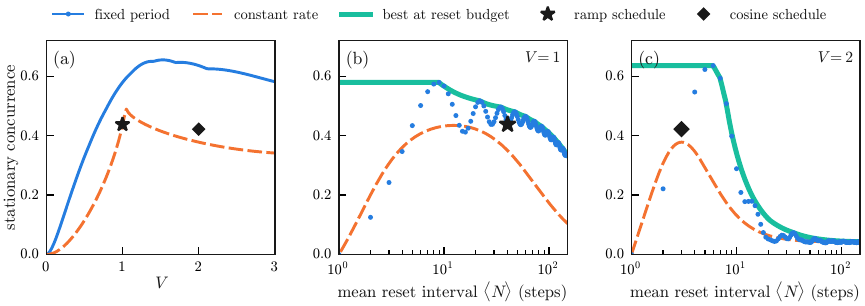}
\caption{Stationary concurrence in the model of Ref.~\cite{Carollo2026NonMarkov} (two qubits, $\Omega=3$, discrete time). (a)~Best fixed period and best constant reset probability vs interaction $V$, with the two age-dependent schedules of Ref.~\cite{Carollo2026NonMarkov}. (b),~(c)~Concurrence vs mean reset interval $\Nav$ at $V=1$ and $V=2$: constant reset probability $p$ ($\Nav=1/p$), each fixed period $K$ (dots), the schedule, and the best renewal protocol with $\Nav$ at least the value on the axis (thick line), which is a random choice between two periods wherever it lies above the dots. Plotted with code written with the assistance of Claude (Anthropic).}
\label{fig:cw}
\end{figure*}

\textit{Time-dependent protocols.}---Carollo and Wald~\cite{Carollo2026NonMarkov} consider two qubits in discrete time, one step being $U = e^{-iH}$ with $H = \Omega(\sigma^x\otimes\one + \one\otimes\sigma^x) + V\,n\otimes n$, $n = (\sigma^z+\one)/2$ and $\Omega=3$, reset to $\ket{{\downarrow\downarrow}}$ with a probability $r(s)$ per step that depends on the age $s$. They show that two age-dependent schedules, a linear ramp at $V=1$ and a cosine at $V=2$, give a larger stationary concurrence than any constant $r$. Equations~\eqref{eq:rhoss}--\eqref{eq:main} hold in discrete time with sums in place of integrals (End Matter), and we compute all steady states exactly as Bohr-frequency filters~\cite{SM}. We confirm their finding: the ramp reaches $0.438$ against $0.435$ for the best constant $r$, and the cosine $0.422$ against $0.378$. A fixed period, however, does far better: $0.580$ with $K=9$ steps at $V=1$, and $0.637$ with $K=6$ at $V=2$ [Fig.~\ref{fig:cw}(a)]. Across $V\in[0,3]$ the best fixed period is never worse than the best constant rate, and at its peak it reaches $0.656$ against $0.490$. Both schedules obey the middle bound of Eq.~\eqref{eq:main}, $0.438\le0.455$ and $0.422\le0.422$.

The advantage persists at equal reset budget [Fig.~\ref{fig:cw}(b,c)]. The ramp has a mean interval $\Nav\approx40.4$ steps. At this budget the optimum alternates at random between periods of $35$ and $47$ steps and reaches $0.487$, against $0.438$ for the ramp and $0.350$ for a constant rate. The cosine schedule has $\Nav\approx3.0$; the budget does not bind there, since the optimal period $K=6$ resets half as often and still wins, with concurrence $0.637$ against $0.422$. Sharp restart is periodic, but its value can be reached by aperiodic protocols: at $V=1$, waiting $9$ steps with probability $0.9$ and $10$ with probability $0.1$ gives a convergent ensemble state with concurrence $0.578$, close to the $0.580$ of the fixed period $K=9$~\cite{SM}.

For the model of Murauer \textit{et al.}~\cite{Murauer2026Entanglement}, $H = -J\sigma^z\otimes\sigma^z + \tfrac{\Omega}{2}(\sigma^x\otimes\one + \one\otimes\sigma^x)$ with $U = e^{-iH}$ and reset to $\ket{00}$, the best fixed period beats the best constant reset probability at all $24\,000$ points of the plane $\Omega\in[0.05,6]$, $J\in[0.05,10]$ that we scanned, raising the median concurrence from $0.27$ to $0.52$; the median optimal period is $3$ steps~\cite{SM}. Over the plane the best values approach, but never exceed, $1/2$ for constant rates and $0.7246$ for fixed periods, the values of the example above. The reason is that at weak transverse field the model reduces to that example: the field couples $\ket{00}$ to $\ket{11}$ in second order, through $\ket{01}+\ket{10}$, with strength $\Omega^2/(4J)$. This also predicts the longest optimal period, $4.66\,J/\Omega^2\approx18\,650$ steps at $\Omega=0.05$, $J=10$~\cite{SM}. The two values are not universal ceilings, however: Hamiltonians with several entangling Bohr frequencies reach $0.54$ with a constant rate and $0.75$ with a fixed period~\cite{SM}. Fixed periods also win for the QFI. For the generator $J_z = (\sigma^z_1+\sigma^z_2)/2$ along $\Omega=1$, the best fixed period reaches $\FQ = 2.05$, above the value $2$ that no unentangled pair of qubits can exceed~\cite{Toth2014Metrology}, while constant rates stay below $0.96$.

\textit{Beyond the theorem.}---Both hypotheses are important. If the reset state depends on the outcome of a measurement made just before the reset~\cite{Perfetto2021Designing}, the successive reset states form a Markov chain whose stationary distribution $\pi$ depends on $F$, and $\rhoss = \sum_j\pi_j\int\muF(\dd T)\,\rbar{T}^{(j)}$, where $\rbar{T}^{(j)}$ is the box average started from the $j$th reset state~\cite{SM}. For fixed $\pi$ this is again a mixture of box averages, but $\pi$ depends nonlinearly on $F$, so the Jensen argument fails.

For non-convex figures of merit, sharp restart can lose. Take $N$ noninteracting spins with $H = \tfrac{\Omega}{2}\sum_i\sigma^x_i$, all reset to spin up, so that $\mean{\sigma^z_i}(a) = \cos\Omega a$. The steady state $\int w(a)\,\rho_1(a)^{\otimes N}\dd a$ is separable, yet any two spins are correlated through the shared reset clock~\cite{Magoni2022Emergent}: $\mean{\sigma^z_i\sigma^z_j}-\mean{\sigma^z_i}\mean{\sigma^z_j} = \operatorname{Var}_w[\cos\Omega a]$, which is concave in $w$. The best Poisson rate gives $0.504$ and the best sharp period $0.540$, but the optimum over all protocols is $0.666$. It is a genuine mixture, spending $32\%$ of the time at age zero (rapid resets) and $68\%$ in cycles of length $\Omega T\approx4.03$~\cite{SM}.

\textit{Outlook.}---Theorem~\ref{thm:main} reduces protocol design to a one-parameter question: how large can a figure of merit of a box-averaged state be? For a many-body quench, $\rbar{T}$ is the energy-basis filter of $\rho_0$ with a sinc kernel of width $1/T$, which tends to the diagonal ensemble as $T\to\infty$. How the negativity or the QFI of these states scales with system size now bounds what any reset protocol can achieve. Conditional resets and non-convex objectives, where the optimum is not a single period, remain open.

\begin{acknowledgments}
\textit{Acknowledgments.}---The author thanks Shlomi Reuveni for useful discussions.
\end{acknowledgments}

\textit{Conflict of interest.}---
The author is a consultant to Quantum X Labs. The company had no role in this work.

\textit{AI use disclosure.}---
The author used Claude (Anthropic), including Claude Opus 5.5, for help with the literature search, derivations, numerical code (including the code that generates the figures) and drafting. The author chose the research direction, directed the work, and reviewed and revised the derivations, as well as the text and references. The numerical code was validated by the author, including by reproducing published values and by independent checks described in the Supplemental Material. The author takes full responsibility for the content.

\textit{Data availability.}---The code and data that reproduce all figures and numbers are available at Ref.~\cite{Freedman2026QSRCode}.

\bibliography{refs}

\section*{End Matter}

\textit{Stationary state.}---The time axis splits into cycles of lengths $\tau_k$. In cycle $k$ the age runs from $0$ to $\tau_k$, so the cycle contributes $R_k = \int_0^{\tau_k}\rho(a)\,\dd a$ to the time integral in Eq.~\eqref{eq:rhoss}. The pairs $(\tau_k,R_k)$ are independent and identically distributed, so by the renewal--reward theorem~\cite{Ross1996Stochastic} the time average converges almost surely to $\E[R]/\E[\tau]$, with
\begin{equation*}
\E[R] = \E\int_0^\infty\one[a<\tau]\,\rho(a)\,\dd a = \int_0^\infty S(a)\,\rho(a)\,\dd a .
\end{equation*}
Fubini's theorem applies because $\|\rho(a)\|_1 = 1$. The same operator is stationary in the ensemble sense. Because the reset is unconditional, the state at time $t$ is $\rho(a(t))$. If the age at $t=0$ is drawn from $w$, with state $\rho(a(0))$, the age law remains $w$ at all times~\cite{Feller1971Introduction}, so the ensemble-averaged state equals $\int_0^\infty w(a)\,\rho(a)\,\dd a = \rhoss$ for all $t$. This holds for every $F$, including sharp restart, for which the initial phase is uniform on $[0,T)$. Convergence from a fixed initial age, by contrast, requires nonlattice $F$, and then follows from the key renewal theorem~\cite{Feller1971Introduction}. For Poisson resetting, $\rhoss = r\int_0^\infty e^{-ra}e^{a\Lgen}\rho_0\,\dd a = r(r-\Lgen)^{-1}\rho_0$, the stationary solution of $\dot\rho = \Lgen\rho + r(\rho_0\Tr\rho - \rho)$. That equation is of Lindblad form, with jump operators $\sqrt{r}\,\ket{\psi_0}\bra{k}$ for any orthonormal basis $\{\ket{k}\}$ when $\rho_0 = \ket{\psi_0}\bra{\psi_0}$.

\textit{Proof of Proposition~\ref{prop:budget}.}---Let $\mathcal{M}$ be the set of probability measures $\mu$ on $[\epsilon, T_{\max}]$ with $\int\mu(\dd T)/T\le1/\tau_{\min}$; the cutoffs make $\mathcal{M}$ weakly compact, and the supremum over all protocols is the limit $\epsilon\to0$, $T_{\max}\to\infty$. The map $\mu\mapsto\int\mu(\dd T)\,\rbar{T}$ is affine and weakly continuous, because $T\mapsto\rbar{T}$ is continuous, so $\mu\mapsto\Phi(\int\mu\,\rbar{T})$ is convex and continuous. By Bauer's maximum principle it attains its maximum on $\mathcal{M}$ at an extreme point. The extreme points of a set of probability measures defined by $n$ linear (in)equality constraints are supported on at most $n+1$ points~\cite{Winkler1988Extreme,Pinelis2012Extreme}; here $n=1$. The optimum is therefore either a single period $T\ge\tau_{\min}$, if the budget does not bind, or two periods $T_1<\tau_{\min}<T_2$ with $\int\mu/T = 1/\tau_{\min}$. In terms of the waiting-time law, the protocol waits $T_i$ with probability $F_i = (\mu_i/T_i)/\sum_j(\mu_j/T_j)$.

\textit{Two-qubit example.}---For $H = J\sigma^x\otimes\sigma^x$ and $\rho_0 = \ket{00}\bra{00}$, $\rho(a)$ has populations $\cos^2 Ja$, $\sin^2 Ja$ on $\ket{00}$, $\ket{11}$ and coherence $\tfrac{i}{2}\sin2Ja$. Every mixture of such states is an $X$ state supported on $\{\ket{00},\ket{11}\}$, whose concurrence is twice the modulus of the coherence~\cite{Wootters1998Entanglement}, so $\Conc = |\mean{\sin2Ja}_w|$. Since $\mean{\sin 2Ja}_{\mathrm{box}\,T} = g(2JT)\ge0$ for every $T$, the concurrence is linear in $\mu$, $\Conc = \int\mu(\dd T)\,g(2JT)$, and the budget problem is a linear program. With $g(x)\le 2/x$, equality at odd multiples of $\pi$, one gets $\Conc\le\int\mu(\dd T)/(JT) = 1/(J\tauav)$. At $J\tauav = \pi$ the measure $\mu = \tfrac14\delta_{\pi/2J}+\tfrac34\delta_{3\pi/2J}$ meets the budget and attains $1/\pi$; its waiting-time law puts probability $\tfrac12$ on each period. The optimum is not unique: any measure on these periods that meets the budget, such as $\tfrac38\delta_{\pi/2J}+\tfrac58\delta_{5\pi/2J}$, also attains it. For Poisson resetting, the middle term of Eq.~\eqref{eq:main} equals the Poisson value here, because $\Conc$ is linear in $\mu$; all of the gain comes from the last inequality.

\textit{Discrete time.}---For a step map $\mathcal{E}$ (for example $\rho\mapsto U\rho U^\dagger$), let $N\ge1$ be the number of steps between resets. From age $s-1$, the next step resets with probability $r(s)$ and otherwise applies $\mathcal{E}$, so $\Pr(N>a) = \prod_{s=1}^a[1-r(s)]$, the convention of Ref.~\cite{Carollo2026NonMarkov}. The stationary age law is $w_a = \Pr(N>a)/\E[N]$ for $a = 0,1,2,\ldots$; the box averages are $\rbar{K} = K^{-1}\sum_{m=0}^{K-1}\mathcal{E}^m(\rho_0)$; and the size-biased law is $\mu_K = K\Pr(N=K)/\E[N]$. Proposition~\ref{prop:mixture}, Theorem~\ref{thm:main} and Proposition~\ref{prop:budget} hold verbatim with these replacements.

\textit{Bohr-frequency filter.}---Write $\rhoss = \hat w(\Lgen)\rho_0$ with $\hat w(\Lgen) = \int_0^\infty w(a)\,e^{a\Lgen}\dd a$. For a closed system with $H\ket{n} = E_n\ket{n}$ and Bohr frequencies $\omega_{nm} = E_n - E_m$,
\begin{equation*}
\begin{aligned}
(\rhoss)_{nm} &= K_w(\omega_{nm})\,(\rho_0)_{nm},\\
K_w(\omega) &= \int_0^\infty w(a)\,e^{-i\omega a}\,\dd a .
\end{aligned}
\end{equation*}
Populations are unchanged, and each coherence is multiplied by the filter at its Bohr frequency~\cite{Sevilla2023Dynamics,Murauer2026Entanglement}. Poisson resetting gives a Lorentzian, $K(\omega) = r/(r+i\omega)$, and sharp restart a sinc, $K(\omega) = e^{-i\omega T/2}\operatorname{sinc}(\omega T/2)$. Designing a protocol amounts to choosing a filter, and the admissible filters are the Fourier transforms of nonincreasing densities. In discrete time the Bohr frequencies are replaced by differences of eigenphases of $U$, and $K_w$ is a power series; this gives the exact steady states used in Fig.~\ref{fig:cw}, with no truncation in age.

\end{document}


\title{Supplemental Material for\texorpdfstring{\\}{ }``Quantum Steady States under Resetting: Sharp Restart Is Optimal''}

\author{Daniel Freedman}
\email{dfreedman@tauex.tau.ac.il}
\affiliation{School of Mathematical Sciences, Tel Aviv University, Tel Aviv 6997801, Israel}

\date{\today}

\maketitle

Equation, figure and proposition numbers without the prefix S refer to the main text. The code and data that produce every number below are in Ref.~\cite{Freedman2026QSRCode}.

\section{Numerical method}
\label{sec:method}

\textit{Discrete time.}---All models are two qubits in discrete time, one step being $U = e^{-iH}$. From age $s-1$ the next step resets with probability $r(s)$, in which case the state becomes $\rho_0$ and the age $0$; otherwise the step applies $U$ and the age becomes $s$. The survival function of the number of steps $N\ge1$ between resets is $S(a) = \Pr(N>a) = \prod_{s=1}^a[1-r(s)]$, the stationary age law is $w_a = S(a)/\E[N]$ with $\E[N] = \sum_{a\ge0}S(a)$, and
\begin{equation}
\rhoss = \sum_{a=0}^\infty w_a\,U^a\rho_0U^{-a}.
\label{eq:S-rhoss}
\end{equation}
A constant reset probability $p$ gives $w_a = p(1-p)^a$; a fixed period $K$ gives $w_a = 1/K$ for $a<K$.

\textit{Exact filter.}---Let $U = \sum_n e^{-i\theta_n}\ket{n}\bra{n}$. In this eigenbasis Eq.~\eqref{eq:S-rhoss} is a filter on the eigenphase differences,
\begin{equation}
\begin{aligned}
(\rhoss)_{nm} &= K_w(\theta_n-\theta_m)\,(\rho_0)_{nm},\\
K_w(\theta) &= \sum_{a=0}^\infty w_a\,e^{-i\theta a},
\end{aligned}
\label{eq:S-filter}
\end{equation}
with the closed forms
\begin{equation}
K_p(\theta) = \frac{p}{1-(1-p)e^{-i\theta}},
\qquad
K_K(\theta) = \frac{1-e^{-i\theta K}}{K\,(1-e^{-i\theta})},
\label{eq:S-closed}
\end{equation}
for a constant probability $p$ and a fixed period $K$ ($K_K(0)=1$). For an age-dependent schedule we sum $S(a)$ until it drops below $10^{-15}$. No age sum is truncated otherwise. The numerical code was written with the assistance of Claude (Anthropic).

\textit{Figures of merit.}---The concurrence is computed from the eigenvalues of $\rho\tilde\rho$ with $\tilde\rho = (\sigma^y\otimes\sigma^y)\rho^*(\sigma^y\otimes\sigma^y)$~\cite{Wootters1998Entanglement}. The QFI for a generator $G$ is $\FQ = 2\sum_{ij}(\lambda_i-\lambda_j)^2/(\lambda_i+\lambda_j)\,|\bra{i}G\ket{j}|^2$ over pairs with $\lambda_i+\lambda_j>0$, where $\rho = \sum_i\lambda_i\ket{i}\bra{i}$~\cite{Braunstein1994Statistical,Toth2014Metrology}. With this normalization $\FQ = 4\operatorname{Var}(G)$ for pure states, and for $G = J_z = (\sigma^z_1+\sigma^z_2)/2$ every separable two-qubit state has $\FQ\le2$~\cite{Toth2014Metrology}.

\textit{Searches.}---The best constant probability is found on $1200$ log-spaced values $p\in[10^{-8},1]$, followed by a local refinement on $200$ points between the neighbors of the best grid value. The best fixed period is found on all $K\le300$ together with $600$ log-spaced values up to $K = 10^7$, followed by a search on up to $600$ integers within $\pm3\%$ of each of the three best values above $300$. The range matters: at weak transverse field the entangling eigenphase difference is tiny, and the optimal period is long, $K = 18\,650$ steps at $\Omega=0.05$, $J=10$ in the model of Sec.~\ref{sec:murauer} (Sec.~\ref{sec:ceilings} explains this value). A search capped at a few hundred steps there produces spurious ``counterexamples'' in which a constant rate seems to win.

\section{Validation}
\label{sec:validation}

\textit{Inequality chain.}---Table~\ref{tab:chain} checks the full chain~(4) for constant reset probabilities in the model of Sec.~\ref{sec:murauer} at $\Omega = J = 1$. The size-biased law of a geometric waiting time is $\mu_K = Kp^2(1-p)^{K-1}$.

\begin{table}[b]
\caption{The chain $\Phi(\rhoss)\le\sum_K\mu_K\Phi(\rbar{K})\le\max_K\Phi(\rbar{K})$ of Eq.~(4) for constant reset probability $p$, Murauer model at $\Omega=J=1$, reset to $\ket{00}$. Left: concurrence; right: QFI for $J_z$.}
\label{tab:chain}
\begin{ruledtabular}
\begin{tabular}{lcccccc}
$p$ & $\Conc(\rhoss)$ & $\E_\mu\Conc$ & $\max_K\Conc$ & $\FQ(\rhoss)$ & $\E_\mu\FQ$ & $\max_K\FQ$ \\
\colrule
0.01 & 0.067 & 0.070 & 0.470 & 0.205 & 0.213 & 1.573 \\
0.03 & 0.074 & 0.087 & 0.470 & 0.215 & 0.255 & 1.573 \\
0.1  & 0.139 & 0.172 & 0.470 & 0.337 & 0.496 & 1.573 \\
0.2  & 0.231 & 0.268 & 0.470 & 0.574 & 0.771 & 1.573 \\
0.4  & 0.239 & 0.280 & 0.470 & 0.529 & 0.744 & 1.573 \\
0.7  & 0.107 & 0.136 & 0.470 & 0.132 & 0.283 & 1.573 \\
\end{tabular}
\end{ruledtabular}
\end{table}

\textit{Single trajectory.}---For the ramp schedule of Sec.~\ref{sec:cw} at $V=1$, we simulated one trajectory of $2\times10^6$ steps, recorded the empirical age distribution, and formed the corresponding time-averaged state. Its concurrence is $0.4382$, against $0.4384$ from Eq.~\eqref{eq:S-filter}.

\textit{Aperiodic protocols near sharp restart.}---Under a fixed period the ensemble-averaged state is periodic and does not converge; $\rhoss$ is its time average. An aperiodic law close to sharp restart has a genuine steady state. Table~\ref{tab:aperiodic} uses waiting times of $9$ steps with probability $1-q$ and $10$ steps with probability $q$ in the Carollo--Wald model at $V=1$, where the best fixed period is $K=9$ with $\Conc = 0.580$. The concurrence approaches $0.580$ as $q\to0$, and the ensemble age distribution converges to $w_a$, more slowly for small $q$.

\begin{table}[b]
\caption{Waiting time $9$ steps with probability $1-q$, $10$ steps with probability $q$; Carollo--Wald model, $V=1$. Last two columns: $\max_a|P_n(a)-w_a|$, the distance of the ensemble age distribution after $n$ steps (starting from a reset) to the stationary one.}
\label{tab:aperiodic}
\begin{ruledtabular}
\begin{tabular}{lcccc}
$q$ & $\Nav$ & $\Conc(\rhoss)$ & $n=1000$ & $n=3000$ \\
\colrule
0.5  & 9.5  & 0.572 & $6\times10^{-4}$ & $5\times10^{-9}$ \\
0.25 & 9.25 & 0.576 & $2\times10^{-3}$ & $2\times10^{-7}$ \\
0.1  & 9.1  & 0.578 & $2\times10^{-2}$ & $2\times10^{-4}$ \\
0.05 & 9.05 & 0.579 & $7\times10^{-2}$ & $6\times10^{-3}$ \\
\end{tabular}
\end{ruledtabular}
\end{table}

\textit{Published values.}---Our implementation reproduces the two-qubit results of Ref.~\cite{Murauer2026Entanglement}, whose stationary state for constant reset probability is Eq.~\eqref{eq:S-rhoss} with $w_a = p(1-p)^a$. There, subsystem $A$ is qubit~1, entropies are in bits, and the Jensen gap is $S(\bar\rho_A)-\sum_m p(1-p)^m S[\rho_A(m)]$. Table~\ref{tab:murauer-published} compares the values; the maximum of the gap is flat, with the same value $0.4983$ at $p = 0.129$ and $p = 0.130$.

\begin{table}[t]
\caption{Reproduction of the two-qubit values of Ref.~\cite{Murauer2026Entanglement} ($\Omega = 1$, $\alpha = J/\Omega$). Limits $p\to0$ evaluated at $p = 10^{-5}$.}
\label{tab:murauer-published}
\begin{ruledtabular}
\begin{tabular}{lcc}
quantity & Ref.~\cite{Murauer2026Entanglement} & this work \\
\colrule
\multicolumn{3}{l}{product reset $\ket{00}$, $\alpha = 1$} \\
max Jensen gap (at $p^*$) & 0.498 (0.130) & 0.4983 (0.129) \\
$S(\bar\rho_A)$, $p\to0$ & 0.9544 & 0.9544 \\
$\bar S_A$, $p\to0$ & 0.4810 & 0.4810 \\
Jensen gap, $p\to0$ & 0.4735 & 0.4735 \\
\multicolumn{3}{l}{Bell reset $\ket{\Phi^+}$, $\alpha = 1$} \\
$S(\bar\rho_A)$, $p\to0$ & 0.8113 & 0.8113 \\
Jensen gap, $p\to0$ & 0.14 & 0.141 \\
\multicolumn{3}{l}{Bell reset, $\alpha = \sqrt{\pi^2-1}$} \\
concurrence of $\bar\rho$ & 1 & 1.000000 \\
\end{tabular}
\end{ruledtabular}
\end{table}

\section{Carollo--Wald model}
\label{sec:cw}

The model of Ref.~\cite{Carollo2026NonMarkov} has $H = \Omega(\sigma^x\otimes\one + \one\otimes\sigma^x) + V\,n\otimes n$ with $n = (\sigma^z+\one)/2$, $\Omega = 3$, one step $U = e^{-iH}$, and reset state $\ket{{\downarrow\downarrow}}$, where $\sigma^z\ket{\downarrow} = -\ket{\downarrow}$. The two schedules are the ramp $r(s) = \min\{0.08,\,10^{-3}(s-1)\}$ at $V=1$ and the cosine $r(s) = [1-\cos(s-1)]/2$ at $V=2$. Reference~\cite{Carollo2026NonMarkov} writes them as functions of $t$ but defines the protocol through the age; we index them by the age $s$. Reference~\cite{Carollo2026NonMarkov} reports its results as plots; Table~\ref{tab:cw} lists the values we obtain.

\begin{table}[t]
\caption{Stationary concurrence in the Carollo--Wald model. ``Middle'' is the size-biased average $\sum_K\mu_K\Conc(\rbar{K})$ of Eq.~(4) for the schedule. Budget optimum: best renewal protocol with $\Nav$ equal to that of the schedule.}
\label{tab:cw}
\begin{ruledtabular}
\begin{tabular}{lcc}
 & $V=1$ & $V=2$ \\
\colrule
schedule & ramp & cosine \\
$\Nav$ of schedule & 40.35 & 3.00 \\
$\Conc$, schedule & 0.438 & 0.422 \\
middle term of Eq.~(4) & 0.455 & 0.422 \\
$\Conc$, best constant $p$ & 0.435 ($p{=}0.081$) & 0.378 ($p{=}0.333$) \\
$\Conc$, constant $p = 1/\Nav$ & 0.350 & 0.378 \\
$\Conc$, best fixed period & 0.580 ($K{=}9$) & 0.637 ($K{=}6$) \\
$\Conc$, budget optimum & 0.487 ($K{=}35,47$) & 0.637 ($K{=}6$) \\
\end{tabular}
\end{ruledtabular}
\end{table}

At $V=1$ the budget optimum puts size-biased weight $0.480$ on $K=35$ and $0.520$ on $K=47$; as a waiting-time law, $35$ steps with probability $0.554$ and $47$ with probability $0.446$. The budget curves of Fig.~2(b,c) are computed by maximizing over all single periods $K\ge\Nav$ and all pairs $K_1<\Nav<K_2\le200$ with $\mu_{K_1}/K_1+\mu_{K_2}/K_2 = 1/\Nav$, as Proposition~2 allows. Across $V\in[0,3]$ (121 values) the best fixed period is never below the best constant rate; the largest values are $0.656$ at $V\approx1.5$ and $0.490$ at $V\approx1.05$, respectively, and the optimal periods lie between $1$ and $12$ steps.

\section{Murauer model}
\label{sec:murauer}

\begin{figure*}[t]
\includegraphics[width=\textwidth]{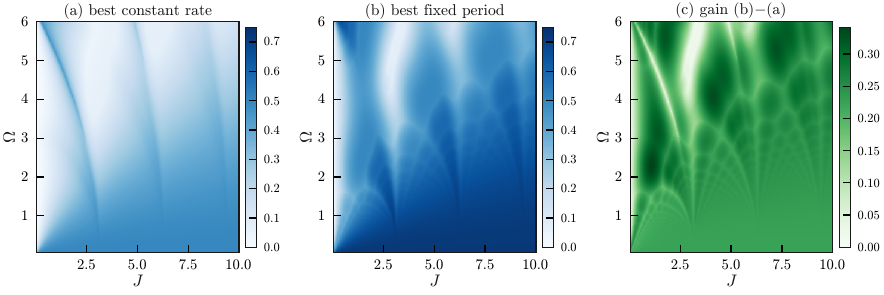}
\caption{Murauer model, reset to $\ket{00}$: best stationary concurrence over (a) constant reset probabilities and (b) fixed periods, on a $120\times200$ grid; (c) the gain (b)$-$(a), which is positive everywhere. Plotted with code written with the assistance of Claude (Anthropic).}
\label{fig:S-plane}
\end{figure*}

The model of Ref.~\cite{Murauer2026Entanglement} has $H = -J\sigma^z\otimes\sigma^z + \tfrac{\Omega}{2}(\sigma^x\otimes\one + \one\otimes\sigma^x)$, one step $U = e^{-iH}$, and reset state $\ket{00}$ with $\sigma^z\ket{0} = \ket{0}$. Figure~\ref{fig:S-plane} shows the best concurrence over constant reset probabilities and over fixed periods on $24\,000$ points, $\Omega\in[0.05,6]$ ($120$ values) and $J\in[0.05,10]$ ($200$ values). The fixed period wins at every point. The smallest gain is $0.0065$, and the median gain is $0.23$, from $0.27$ to $0.52$, a median factor of $1.9$. The optimal period has median $3$ steps, and $83\%$ of the plane needs $20$ steps or fewer. The longest optimal period, $18\,650$ steps, occurs at the weakest field, $\Omega = 0.05$, $J=10$ (Secs.~\ref{sec:method} and~\ref{sec:ceilings}).

\begin{figure}[t]
\includegraphics[width=\columnwidth]{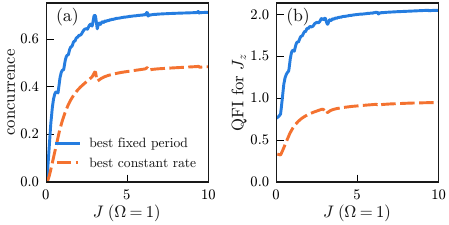}
\caption{Murauer model along $\Omega=1$, reset to $\ket{00}$: (a) stationary concurrence and (b) QFI for $J_z = (\sigma^z_1+\sigma^z_2)/2$, best fixed period vs best constant reset probability. Separable states have $\FQ\le2$. Plotted with code written with the assistance of Claude (Anthropic).}
\label{fig:S-line}
\end{figure}

Figure~\ref{fig:S-line} shows the concurrence and the QFI for $J_z$ along $\Omega=1$ ($400$ values of $J$). For the QFI the best fixed period reaches $2.05$ (median $2.00$) and exceeds the separable bound $\FQ = 2$ on $51\%$ of the line. The best constant rate reaches $0.95$ (median $0.91$), and the gap between the two is never below $0.44$.

\section{Two-qubit values}
\label{sec:ceilings}

Over the Murauer plane the largest values are $0.49996$ for constant rates and $0.72458$ for fixed periods, both at the corner $\Omega = 0.05$, $J = 10$. They coincide, to the resolution of the grid, with the two values of the continuous-time example in the main text, $1/2$ for Poisson resetting and $\Conc^* = \max_x(1-\cos x)/x = 0.72461$ for sharp restart, because at weak field the model reduces to that example.

\textit{Weak-field limit.}---In the basis $\ket{\Phi^\pm} = (\ket{00}\pm\ket{11})/\sqrt2$, $\ket{T} = (\ket{01}+\ket{10})/\sqrt2$, $\ket{S} = (\ket{01}-\ket{10})/\sqrt2$, the Hamiltonian of Sec.~\ref{sec:murauer} has eigenstates $\ket{\Phi^-}$ and $\ket{S}$ with energies $-J$ and $J$, and on $\mathrm{span}\{\ket{\Phi^+},\ket{T}\}$ it is $\big(\begin{smallmatrix}-J&\Omega\\\Omega&J\end{smallmatrix}\big)$, with eigenvalues $\pm E_1$, $E_1 = \sqrt{J^2+\Omega^2}$. For $\Omega\ll J$ the lower eigenvector is $\ket{\Phi^+}$ up to $O(\Omega/J)$, with energy $-J-\delta$, $\delta = E_1-J\approx\Omega^2/(2J)$. Neglecting the admixture of $\ket{T}$, and up to a global phase,
\begin{equation*}
e^{-iHa}\ket{00}\approx\cos\frac{\delta a}{2}\ket{00}+i\sin\frac{\delta a}{2}\ket{11},
\end{equation*}
the trajectory of the main-text example with $J$ replaced by $\delta/2\approx\Omega^2/(4J)$: the field couples $\ket{00}$ to $\ket{11}$ in second order through $\ket{T}$. The optimal period is then $K^*\approx x^*/\delta\approx2x^*J/\Omega^2$, with $x^* = 2JT^* = 2.3311$ the root of $\tan(x/2) = x$, and the optimal constant probability is $p^*\approx\delta$. At $\Omega = 0.05$, $J = 10$, $\delta = 1.2500\times10^{-4}$, so $K^* = 18\,649$ and $p^* = 1.25\times10^{-4}$; the searches of Sec.~\ref{sec:method} find $K = 18\,650$ ($\Conc = 0.72458$) and $p = 1.25\times10^{-4}$ ($\Conc = 0.49996$).

\textit{Random Hamiltonians.}---We also drew $300$ random two-qubit Hamiltonians, $H = (A+A^\dagger)/2$ with $A$ a complex Gaussian matrix, rescaled to a spectral norm uniform in $[0.2,3]$, each with a random product reset state. Neither value was exceeded (the largest were $0.39$ and $0.62$), the best fixed period was never worse than the best constant rate, and the median gain was $0.21$.

\textit{Larger values.}---The two values are nevertheless not universal ceilings for two qubits reset to a product state. They belong to dynamics with a single entangling Bohr frequency; with several, the concurrence along the trajectory can rise faster and stay near $1$ longer than a sinusoid. In the basis $(\ket{00},\ket{01},\ket{10},\ket{11})$, with reset state $\ket{00}$,
\begin{equation*}
\begin{aligned}
H_A &= \tfrac94\big(\ket{00}\bra{11}+\mathrm{h.c.}\big)+\tfrac54\big(\ket{11}\bra{01}+\mathrm{h.c.}\big)\\
&\quad-4\ket{11}\bra{11}-\tfrac92\ket{01}\bra{01},\\
H_B &= -\tfrac34\,\sigma^x\otimes\sigma^x-\tfrac94\,\sigma^y\otimes\sigma^y+\sigma^x\otimes\one-\sigma^x\otimes\sigma^z
\end{aligned}
\end{equation*}
give $\Conc = 0.540$ under Poisson resetting at rate $r=1$ ($H_A$) and $\Conc = 0.750$ under sharp restart with $T = 1$ ($H_B$). Both survive in the discrete-time setting used here: one step $U = e^{-iH_A/2}$ with constant probability $p = 0.01$ gives $0.545$, and one step $U = e^{-iH_B/17}$ (spectral norm $0.22$, inside the range sampled above) with a period of $17$ steps gives $0.7254$. Local optimization over all two-qubit Hamiltonians gives slightly larger values; the random sample above contained no such Hamiltonians.

\section{Non-convex example}
\label{sec:nonconvex}

Take $N$ noninteracting spins with $H = \tfrac{\Omega}{2}\sum_i\sigma^x_i$, all reset to spin up. Each spin has $\mean{\sigma^z}(a) = \cos\Omega a$, and $\rhoss = \int w(a)\,\rho_1(a)^{\otimes N}\dd a$, so
\begin{equation}
\begin{aligned}
\mean{\sigma^z_i\sigma^z_j}-\mean{\sigma^z_i}\mean{\sigma^z_j} &= \E_w[\cos^2\Omega a] - \E_w[\cos\Omega a]^2\\
&= \operatorname{Var}_w[\cos\Omega a].
\end{aligned}
\end{equation}
With $x = \Omega T$, a box of length $T$ gives $c_1(x) = \E[\cos] = \sin x/x$ and $c_2(x) = \E[\cos^2] = \tfrac12 + \sin 2x/(4x)$, and Poisson resetting at rate $r$ gives $\E[\cos] = r^2/(r^2+\Omega^2)$ and $\E[\cos^2] = \tfrac12 + r^2/[2(r^2+4\Omega^2)]$. For a protocol with size-biased law $\mu$, the correlation is $\E_\mu[c_2]-(\E_\mu[c_1])^2$, which is concave in $\mu$. The best Poisson rate is $r\approx0.273\,\Omega$, giving $0.504$; the best fixed period is $\Omega T\approx3.66$, giving $0.540$.

To find the optimum over all protocols, note that for fixed $m = \E_\mu[c_1]$ the largest $\E_\mu[c_2]$ is the upper concave envelope, at $m$, of the curve $\{(c_1(x),c_2(x)): x>0\}$ together with its endpoint $(1,1)$ at $x\to0$. Maximizing the envelope minus $m^2$ gives $0.6656$, attained by $\mu = 0.316\,\delta_{0} + 0.684\,\delta_{4.029/\Omega}$. The atom at $T\to0$ is the limit of very rapid resets, during which the spins are held at $\rho_0$; the protocol therefore alternates between bursts of rapid resets and cycles of length $\Omega T\approx4.03$. It is not a single period, and it beats the best one by $0.125$.

\section{Conditional resets}
\label{sec:conditional}

Suppose that just before each reset one measures $\{P_k\}$ and resets to $\sigma_k$ when the outcome is $k$~\cite{Perfetto2021Designing}. Let $j_m$ be the reset state at the start of cycle $m$ and $\tau_m$ its length. The waiting time $\tau_m$ is drawn from $F$ independently of $j_m$ and of the past, while $j_{m+1}$ depends on $j_m$ and $\tau_m$ through $\Pr(j_{m+1}=k\mid j_m=j,\tau_m=\tau) = \Tr[P_k e^{\tau\Lgen}\sigma_j]$. The reset states thus form a Markov chain with transition matrix $M_{jk} = \int F(\dd\tau)\Tr[P_ke^{\tau\Lgen}\sigma_j]$ and stationary distribution $\pi = \pi M$. The renewal--reward argument applied to cycles in stationarity gives
\begin{equation}
\begin{aligned}
\rhoss &= \frac{1}{\tauav}\sum_j\pi_j\int F(\dd T)\int_0^T e^{a\Lgen}\sigma_j\,\dd a\\
&= \sum_j\pi_j\int\muF(\dd T)\,\rbar{T}^{(j)},
\end{aligned}
\end{equation}
where $\rbar{T}^{(j)}$ is the box average started from $\sigma_j$. For fixed $\pi$ this is a mixture of box averages, but $\pi$ depends on $F$ through $M$, so $\rhoss$ is not affine in $\muF$, and the proof of Theorem~1 does not apply.

\bibliography{refs}